\documentclass[a4paper,11pt]{article}
\pdfoutput=1
\usepackage{jheppub}
\usepackage[T1]{fontenc}
\usepackage{graphicx}
\usepackage{amsmath,amssymb}
\usepackage{xcolor}
\usepackage{xspace}

\newcommand{\dd}{\mathrm{d}}
\newcommand{\ii}{\mathrm{i}}
\newcommand{\cC}{\mathcal{C}}
\newcommand{\cD}{\mathcal{D}}

\newcommand{\cN}{\mathcal{N}}
\newcommand{\cW}{\mathcal{W}}
\newcommand{\cA}{\mathcal{A}}
\newcommand{\cB}{\mathcal{B}}

\begin{document}

\title{Moving defects, worldvolume horizons and pole skipping}
\author[a,b]{Dmitry Ageev,}
\author[c]{Mihailo \v{C}ubrovi\'c,}
\author[d]{Filip Her\v{c}ek}
\affiliation[a]{Steklov Mathematical Institute, Russian Academy of Sciences, Gubkin str. 8, 119991 Moscow, Russia}
\affiliation[b]{Institute for Theoretical and Mathematical Physics, Lomonosov Moscow State University, 119991 Moscow, Russia}
\affiliation[c]{Center for the Study of Complex Systems, Institute of Physics Belgrade, University of Belgrade, Pregrevica 118, 11080 Belgrade, Serbia}
\affiliation[d]{Institute for Theoretical Physics, University of Amsterdam, Amsterdam, 1098XH, NL}
\emailAdd{ageev@mi-ras.ru}
\emailAdd{mcubrovic@gmail.com}
\emailAdd{f.hercek@uva.nl}

\abstract{
We model a moving defect in a strongly coupled thermal plasma by a dragging probe brane in the background of a Schwarzschild AdS black hole. Analysis of the retarded propagator corresponding to the displacement of the fluctuating brane reveals a tower of pole skipping points, at frequencies $\omega_n=-2\pi in T_{wv}$ and at special values of momentum along the defect. Crucially, pole skipping is governed by the horizon of the induced metric on the worldvolume of the brane, rather than by the spacetime black hole horizon. We argue that this situation corresponds to a defect in nonequilibrium steady state sustained by the drag force and discuss possible relation to defect CFTs.
}

\maketitle

\section{Introduction}

The phenomenon of pole skipping is a well-studied but, in our opinion, still somewhat bewildering finding in holographic correlation functions. It ties holography, hydrodynamics, conformal field theories (CFTs) and chaos together in a tight knot, and thus has the potential to provide a deeper insight into these fields. However, despite the wealth of important results and formal developments, there is a nagging feeling that we cannot yet understand \emph{why} exactly this happens. In other words, what is the underlying mechanism that ties together the bulk, CFT and chaos aspects of pole skipping?

The saga started with the discovery of
\cite{PoleSkipGrozdanov} that the Lyapunov exponent and
butterfly velocity of holographic gauge theories can be
found already at the level of linear response, encapsulated
in the 2-point functions of the stress-energy tensor and
computed from linearized metric fluctuations in the bulk.
In the classical Einstein-gravity limit, the Lyapunov
exponent saturates the celebrated MSS bound \cite{MSSbound},
while both chaos parameters can also be obtained from the
shock-wave calculation in the bulk
\cite{BlackButter,ShocksStringy}. This brings us to the
first remarkable feature of pole skipping: information
about chaotic dynamics, ordinarily obtained from four-point
functions, can already be encoded in the analytic structure
of linear response. This connection was developed in
\cite{Blake:2017ris,Blake:2018leo,Blake:2021wqj}.

The second remarkable feature, elucidated in \cite{PoleSkipScalar,PoleSkipFermi,Grozdanov:2019uhi} and studied in great detail in \cite{Natsuume:2019sfp,Ahn:2019rnq}, is that the \emph{regularity} requirement for linearized fluctuations can fail to select a unique solution at special complex frequencies and momenta. In other words, at pole skipping points the usual infalling condition does not uniquely determine the bulk solution, and the boundary correlator can inherit this ambiguity. For the correlation functions, this means that they can have the form $0/0$, and thus one needs to specify along which direction to take the limit to the pole skipping point $(\omega_*,k_*)$ in frequency-momentum space. Although the local horizon mechanism is understood, the microscopic interpretation of this non-uniqueness remains an open question in general. Furthermore, not all pole skipping points encode chaos: in particular, the lower-half-plane matter-sector points do not by themselves determine a Lyapunov exponent or a butterfly velocity. Relations between matter-sector pole skipping and scalar or vector exchange contributions to out-of-time-order correlators have nevertheless been established in certain holographic models \cite{Kim:2020ScalarVector,KimLeeNishida:2022}.

To further amplify the confusion, pole skipping can survive the zero-temperature limit in
special cases \cite{Natsuume:2020snz}, away from maximal chaos \cite{Choi:2020tdj}, and in two-dimensional boundary CFTs \cite{DasEzhuthachanKundu:2019}. The recent work \cite{Gao:2025ohk} has brought some clarification on the matter, connecting pole skipping at nonmaximal chaos to stringy horizon physics in a variant of the SYK model. It remains to understand how broadly these connections extend to other operators and nonequilibrium states.

Pole skipping has also been investigated in D3/D7 systems, and in metric perturbations in the presence of a worldvolume electric field \cite{BaishyaEtAl:2024}. For heavy quark probes, the velocity dependence of the holographic drag force has also been related to the butterfly velocity \cite{Ageev:2021DragChaos} and, more recently, to entanglement membrane dynamics and scalar pole skipping \cite{Ageev:2026DragMembrane}. Our analysis instead concerns the normal displacement correlators of a uniformly trailing extended defect.\footnote{For a review of holographic approaches to the quark-gluon plasma, see \cite{Arefeva:2014QGP}.}

In this paper we are motivated by the quest to understand better the formal structure of pole skipping points, in the hope of eventually also shedding light on their microscopic interpretation. We consider pole skipping \emph{on the worldvolume} of a moving extended probe brane in a thermal black-brane background. We find an infinite tower of pole skipping points, just as in many examples from the literature, and identify the following features of the displacement correlators. First, pole skipping is controlled by the \emph{worldvolume horizon}, whose temperature determines the resonant frequencies, while the transverse-normal and velocity-longitudinal sectors generally have different special momenta. Second, the parameter $k$ is the physical momentum tangent to the defect, carried by its normal displacement fields; this independent momentum is absent in the particle limit. Third, we discuss the interpretation of the brane as a moving defect. The bulk setup is then related to displacement operator correlators in a defect field theory \cite{Billo:2016cpy,Barrat:2024aoa,Li:2026udh,Giombi:2026kdz}, where the motion of the defect describes a nonequilibrium steady state (see \cite{NakamuraOoguri:2013,Hoshino:2014nfa} for other examples of holographic nonequilibrium steady states). Moving extended defects and their induced horizons have previously been studied in holographic energy loss problems \cite{JaniszewskiKarch:2011,FuiniKarch:2012}, and linear perturbations of moving membranes were analyzed in \cite{Janiszewski:2012membrane} and a lot is known, but to the best of our knowledge the existence of pole skipping has never been checked so far.

The plan of the paper is the following. In Section 2 we describe the bulk setup---a trailing probe brane analogous to the trailing string of the classic heavy-quark drag-force model. In Section 3 we write the fluctuation equations and find the pole skipping points in the retarded 2-point correlator. Section 4 presents the numerical calculation of the same correlator and discusses the relation to defect CFTs. Section 5 sums up the conclusions.

\section{Setup: heavy moving defect}

We consider a defect with $p$ spatial dimensions
moving through a strongly coupled thermal plasma.
Holographically, we model it by a probe brane with
an $\ell$-dimensional worldvolume, $\ell=p+2$,
in a planar AdS${}_{d+1}$ black-brane background.
The brane is treated as an effective constant-tension
object rather than a specific fundamental D-brane,
with phenomenological tension $\mathcal T_{\rm def}$.
Its Nambu--Goto action reads:
\begin{align}
S=-\mathcal T_{\rm def}\int \dd^\ell\sigma\,\sqrt{-\det\gamma_{ab}},\label{action}
\end{align}
where $\sigma^a=(\tau,\sigma,\tilde{\sigma}^i)$,
$i=1,\ldots,p$, are the worldvolume coordinates
and $\gamma_{ab}$ is the induced metric on the brane.
We use coordinates adapted to the brane motion:
\begin{equation}
(t,r,\mathbf y,x,\mathbf z),\nonumber
\end{equation}
where $r$ is the AdS radial coordinate, $\mathbf y\in\mathbb R^p$ denotes the tangent directions (along the brane), $x$ denotes the coordinate along the direction of motion, i.e., normal to the brane, and $\mathbf z\in\mathbb R^{c-1}$ denotes the remaining directions. The spacetime metric of the Schwarzschild black brane is
\begin{align}
\dd s^2={}&-r^2f(r)\,\dd t^2+\frac{\dd r^2}{r^2f(r)}+r^2\left(\dd\mathbf y^2+\dd x^2+\dd\mathbf z^2\right),\nonumber\\
f(r)={}&1-\frac{r_h^d}{r^d},\qquad r_h=\frac{4\pi T}{d}.\label{metric}
\end{align}
We set the AdS radius to unity throughout. The vectors $\mathbf y$ and $\mathbf z$ have $p$
and $c-1$ components, respectively, where
$c=d-p-1$ is the codimension of the defect.
Thus $\ell+c=d+1$. We consider $d\geq2$,
$1\leq p<d-2$, $0\leq v<1$ and $T>0$. The AdS boundary is at $r\to\infty$, while the black brane horizon is located at $r=r_h$. We use the static gauge:
\begin{align}
t=\tau,\qquad r=\sigma,\qquad y^i=\tilde{\sigma}^i,\qquad i=1,\ldots,p,
\end{align}
and consider the homogeneous trailing ansatz, a higher-dimensional generalization of the classic model of a heavy quark (point gauge-charged defect) moving through plasma in \cite{GubserDragForce,HerzogDragForce,
JaniszewskiKarch:2011,FuiniKarch:2012}:
\begin{align}
X(\tau,\sigma)=v\tau+\xi(\sigma),\qquad Z^A(\tau,\sigma,\tilde{\sigma}^i)=0,\qquad A=1,\ldots,c-1.\label{ansatzdrag}
\end{align}
The dual interpretation is that of an infinitely massive (``heavy``) planar external defect moving with constant velocity $v$ normally to one of its own extended directions through the thermal plasma. We work in the classical probe approximation and place the defect at the AdS boundary. From now on, we will repeatedly use the abbreviation
\begin{align}
\cC\equiv (1-v^2)d+2\ell v^2=d+(2\ell-d)v^2=d+(d-2c+2)v^2.\label{qCdef}
\end{align}
In order to write the Nambu-Goto action, we need to construct the induced worldvolume metric. For the ansatz \eqref{ansatzdrag} it reads:
\begin{align}
\gamma_{\tau\tau}
&=
-\sigma^2f(\sigma)+\sigma^2v^2,
&
\gamma_{\tau\sigma}
&=
\sigma^2v\,\xi'(\sigma),
&
\gamma_{\sigma\sigma}
&=
\frac{1}{\sigma^2f(\sigma)}
+
\sigma^2\xi'(\sigma)^2,
\nonumber\\
\gamma_{ij}
&=
\sigma^2\delta_{ij}.
\end{align}
The reduced Nambu-Goto density (\ref{action}) now takes the form
\begin{align}
\mathcal L_{\rm NG}\propto\sigma^p\sqrt{1-\frac{v^2}{f(\sigma)}+\sigma^4f(\sigma)\xi'(\sigma)^2}.
\end{align}
Since $\xi$ enters only through its derivative, its conjugate momentum is conserved:
\begin{equation}
\Pi_\xi={}\frac{\sigma^{p+4}f(\sigma)\xi'(\sigma)}{\sqrt{1-\frac{v^2}{f(\sigma)}+\sigma^4f(\sigma)\xi'(\sigma)^2}}=\mathrm{const}.\label{xiconserved}
\end{equation}
The physical canonical momentum flux per unit volume is $-\mathcal T_{\rm def}\Pi_\xi$. Solving \eqref{xiconserved} for $\xi'(\sigma)$ gives
\begin{align}
\xi'(\sigma)^2=\frac{\Pi_\xi^2\left[f(\sigma)-v^2\right]}{\sigma^4f(\sigma)^2\left[\sigma^{2\ell}f(\sigma)-\Pi_\xi^2\right]}.\label{xiprimegeneral}
\end{align}
The numerator and denominator in \eqref{xiprimegeneral} must vanish at the same radial position $\sigma_s$ for the solution to remain real and regular. This happens when
\begin{align}
f(\sigma_s)=v^2
\qquad\Longrightarrow\qquad
\sigma_s^d=\frac{r_h^d}{1-v^2}.
\label{sigmas}
\end{align}
and therefore $\Pi_\xi^2=v^2\sigma_s^{2\ell}$. Substituting into \eqref{xiprimegeneral}, one obtains the physical (positive) trailing branch:
\begin{align}
\xi'(\sigma)=\frac{v\sigma_s^\ell}{\sigma^2f(\sigma)}\sqrt{\frac{f(\sigma)-v^2}{\cN(\sigma)}},\label{xiprime}
\end{align}
where we have defined
\begin{align}
\cN(\sigma)\equiv\sigma^{2\ell}f(\sigma)-v^2\sigma_s^{2\ell}.\label{Ndef}
\end{align}
For $v>0$, the worldvolume horizon lies outside
the spacetime horizon, $\sigma_s>r_h$, while
the two horizons coincide for $v=0$. For general spacetime dimension $d$ and brane dimension $p$ we can understand the asymptotics $\xi(\sigma)$ at large $\sigma=r$. Imposing $\xi(\infty)=0$ we get
\begin{align}
\xi(\sigma)=-v\sigma_s^\ell\int_\sigma^\infty\frac{\dd\rho}{\rho^2f(\rho)}\sqrt{\frac{f(\rho)-v^2}{\rho^{2\ell}f(\rho)-v^2\sigma_s^{2\ell}}}.\label{soldragging}
\end{align}
The integrand is positive outside the worldvolume horizon, so for $v>0$ the profile satisfies $\xi(\sigma)<0$ and trails behind the boundary defect. At large radius we thus have
\begin{equation}
\xi(\sigma)=-\frac{v\sigma_s^\ell\sqrt{1-v^2}}{(\ell+1)\sigma^{\ell+1}}.+\cdots.\label{xiasymp}
\end{equation}
The crucial point is that the induced metric itself exhibits a horizon. This is the worldvolume horizon, distinct from the black hole horizon at $r_h$. We will show that, unsurprisingly perhaps, \emph{it is precisely the worldvolume horizon where the pole skipping happens}, not the black brane horizon. We will now find the location of the worldvolume horizon and determine its temperature. Introducing the shifted worldvolume time as
\begin{align}
\dd\hat\tau=\dd\tau+\frac{\gamma_{\tau\sigma}}{\gamma_{\tau\tau}}\,\dd\sigma,\label{timeshift}
\end{align}
we can diagonalize the induced (worldvolume) metric as
\begin{align}
\dd s^2_{\rm wv}=-\sigma^2\left[f(\sigma)-v^2\right]\dd\hat\tau^2+\frac{\sigma^{2\ell-2}}{\cN(\sigma)}\dd\sigma^2+\sigma^2\dd\mathbf y^2.\label{wvdiag}
\end{align}
The worldvolume horizon is located at the common zero of $f-v^2$ and $\cN$, and that is precisely the point $\sigma_s$ defined in \eqref{sigmas}. From the usual Euclidean regularity condition and using $r_h=4\pi T/d$ and $\sigma_s=r_h(1-v^2)^{-1/d}$ we determine the temperature $T_{\rm wv}$ of the worldvolume horizon as
\begin{align}
T_{\rm wv}=T\left(1-v^2\right)^{\frac{d-2}{2d}}\sqrt{1+\frac{d-2c+2}{d}v^2}.
\label{wvtemp}
\end{align}
The distinction between the ambient temperature $T$
and the induced worldvolume temperature $T_{\rm wv}$
is a familiar feature of holographic probe systems.
For instance, for the trailing string in AdS$_5$,
corresponding to $d=4$ and $\ell=2$, one recovers
$T_{\rm wv}=T(1-v^2)^{1/4}$, which controls the
stochastic fluctuations of a moving heavy quark
\cite{Giecold:2009cg,Casalderrey-Solana:2009ifi}.
More generally, induced horizons and effective
temperatures have been studied in both time-dependent
and stationary driven holographic probe systems
\cite{DasNishiokaTakayanagi:2010,NakamuraOoguri:2013}.

An important distinction concerns the normalization
of time. The temperature $T_{\rm wv}$ in
\eqref{wvtemp} is defined with respect to the time
$\hat\tau$, which coincides with the plasma-frame
time at the AdS boundary. The proper time of the
moving defect is instead
\begin{align}
t_{\rm p}=\sqrt{1-v^2}\,\hat\tau,
\end{align}
and the corresponding proper effective temperature is
\begin{align}
T_{\rm eff}
\equiv\frac{T_{\rm wv}}{\sqrt{1-v^2}}
=T\left(1-v^2\right)^{-1/d}\sqrt{\frac{\cC}{d}}
=\frac{\sigma_s}{4\pi}\sqrt{d\cC}.
\label{propertemperature}
\end{align}
The distinction between these two normalizations
is important when comparing defect correlation
functions with those of an equilibrium system
defined in the rest frame of the defect
\cite{NakamuraOkabayashi:2025}.

Although the induced horizon provides a natural
thermal scale for the displacement fluctuations,
the underlying configuration is not in global
thermal equilibrium. Its nonequilibrium character
follows from the nonvanishing energy flux, rather than simply from
the difference between $T$ and $T_{\rm wv}$.

\section{Fluctuations and pole skipping}

We now formulate the fluctuation equations on the induced worldvolume geometry, define the gauge-invariant quantities and then solve their equations of motion. At this point, it is important to understand what it means in worldvolume language that the defect has a tangent momentum. A naive ansatz of the form $e^{-\ii\omega\tau+\ii k_x\xi(\sigma)}$ does not introduce an independent normal momentum variable because $k_x$ can always be absorbed into a redefinition of the radial profile. By contrast, the coordinates $\mathbf y$ are physical defect coordinates, and the factor $e^{\ii\mathbf k\cdot\mathbf y}$ carries genuine tangential momentum. In order to identify the gauge-invariant fluctuating quantities we follow the known prescriptions of holographic hydrodynamics \cite{Kovtun:2005ev} and write a general infinitesimal perturbation:
\begin{align}
\delta X^\mu=\left(\delta t,\delta r,\delta y^1,\ldots,\delta y^p,\delta x,\delta z^1,\ldots\delta z^{c-1}\right).\end{align}
The background tangent vectors are simply the derivatives of the embedding map,
\begin{align}
e_\tau^\mu
&=
(1,0,\mathbf 0_p,v,\mathbf 0_{c-1}),
\nonumber\\
e_\sigma^\mu
&=
(0,1,\mathbf 0_p,\xi'(\sigma),\mathbf 0_{c-1}),
\nonumber\\
e_i^\mu
&=
(0,0,\delta_i{}^j,0,\mathbf 0_{c-1}).
\end{align}
Under an infinitesimal worldvolume diffeomorphism $\epsilon^a=(\epsilon^\tau,\epsilon^\sigma,\epsilon^i)$ the embedding changes as $\delta_\epsilon X^\mu=\epsilon^ae_a^\mu$, or in component notation:
\begin{align}
\delta t\to\delta t+\epsilon^\tau,
~~
\delta r\to
\delta r+\epsilon^\sigma,
~~
\delta y^i\to
\delta y^i+\epsilon^i,
~~
\delta x\to
\delta x+v\epsilon^\tau+\xi'(\sigma)\epsilon^\sigma.
\end{align}
Therefore, the gauge-invariant displacement along the velocity is
\begin{align}
\Phi_\parallel=\delta x-v\delta t-\xi'(\sigma)\delta r,\label{GIcomb}
\end{align}
while the transverse (normal) combinations are simply
\begin{align}
\Phi_A=\delta z^A,\qquad A=1,\ldots,c-1. \label{GIz}
\end{align}
In the static gauge, where $\delta t=\delta r=\delta y^i=0$, one has $\Phi_\parallel=\delta x$. The important conclusion is that there is no independent physical mode associated with $\delta r$, and the fluctuations $\delta y^i$ are tangential gauge modes (this is analogous to the fact that one may put $\delta g_{ri}=0$ when computing metric fluctuations, as in \cite{Kovtun:2005ev}).

Expansion of the Nambu-Goto action to quadratic order in the fluctuations gives, for transverse and longitudinal fluctuations respectively:
\begin{align}
S_A^{(2)}&=-\frac{\mathcal T_{\rm def}}{2}\int\dd^\ell\sigma\,\sqrt{-h}\,K_\perp(\sigma) h^{ab}\partial_a\Phi_A\partial_b\Phi_A,~~K_\perp(\sigma)=\sigma^2\label{quadperp}\\
S_\parallel^{(2)}&=-\frac{\mathcal T_{\rm def}}{2}\int\dd^\ell\sigma\,\sqrt{-h}\, K_\parallel(\sigma)h^{ab}\partial_a\Phi_\parallel\partial_b\Phi_\parallel,~~K_\parallel(\sigma)=\frac{\cN(\sigma)}{\sigma^{2\ell-2}\left(f(\sigma)-v^2\right)}.\label{quadpar}
\end{align}
Here, $h_{ab}$ is the background induced metric:
\begin{align}
h_{ab}=g_{ab}+\sigma^2u_au_b,\qquad u_a\equiv\partial_a x_0=(v,\xi',\mathbf 0_p),
\end{align}
where $g_{ab}$ is the pullback of the $(t,r,\mathbf y)$ part of the target metric. Varying the quadratic actions (\ref{quadperp}-\ref{quadpar}), one obtains the polarization-dependent covariant equation
\begin{align}
\partial_a\left(\sqrt{-h}\,K_\alpha(\sigma)h^{ab}\partial_b\Phi_\alpha\right)=0,\qquad \alpha\in\lbrace\perp,\parallel\rbrace.\label{mastercov}
\end{align}
In the diagonal worldvolume coordinates introduced in (\ref{wvdiag}) we expand the fluctuations in Fourier modes,
\begin{align}
\Phi_\alpha(\hat\tau,\sigma,\mathbf y)=e^{-\ii\omega\hat\tau+\ii\mathbf k\cdot\mathbf y}\phi_\alpha(\sigma)\label{Fourier}
\end{align}
The frequency is unchanged by the radial time shift. Indeed, writing $\hat\tau=\tau+g(\sigma)$, one has $\partial_{\hat\tau}=\partial_\tau$ at fixed $\sigma$, and the radial phase $e^{-\ii\omega g(\sigma)}$ is absorbed into the radial profile. We choose the integration constant so that $g(\infty)=0$, therefore the boundary source carries the same frequency in the two coordinate systems. Now we can substitute the diagonal metric into \eqref{mastercov} and get the equation of motion for the fluctuations:
\begin{align}
\partial_\sigma\left[\sigma^pK_\alpha(\sigma)\mathcal{H}(\sigma)\phi_\alpha'(\sigma)\right]+\frac{\sigma^pK_\alpha(\sigma)}{\mathcal{H}(\sigma)}\left[\omega^2-\left(f(\sigma)-v^2\right)k^2\right]\phi_\alpha(\sigma)=0.\label{masterphi}
\end{align}
where we have denoted
\begin{align}
\mathcal H(\sigma)\equiv\frac{\sqrt{\left[f(\sigma)-v^2\right]\cN(\sigma)}}{\sigma^p}.\label{Hdef}
\end{align}
For further use and for the analysis of pole skipping, we will rewrite the equation of motion in a more streamlined form. Introducing dimensionless variables
\begin{align}
z=\frac{\sigma}{\sigma_s},\qquad\bar\omega=\frac{\omega}{\sigma_s\sqrt{1-v^2}},\qquad\bar k=\frac{k}{\sigma_s},\label{dimless}
\end{align}
and dividing the entire radial equation by the nonzero constant
$\sigma_s^\ell\sqrt{1-v^2}$ in the transverse sector and
$\sigma_s^\ell/\sqrt{1-v^2}$ in the longitudinal sector,
we can write the fluctuation equation in terms of the functions
\begin{align}
\cD_{d,\ell}(z)&\equiv z^{2\ell}-v^2-\left(1-v^2\right)z^{2\ell-d},\nonumber\\
\cW_{d,\ell}(z)&\equiv\sqrt{\frac{(z^d-1)\cD_{d,\ell}(z)}{z^d}},\nonumber\\
h_d(z)&\equiv 1-z^{-d},\nonumber\\
q_\perp(z)&\equiv z^2,\qquad q_\parallel(z)=z^{d-2\ell+2}\frac{\cD_{d,\ell}(z)}{z^d-1}.\label{dimensionlessfunctions}
\end{align}
The fluctuation equation for both polarizations can now be written as
\begin{align}
\frac{\dd}{\dd z}
\left[q_\alpha(z)\cW_{d,\ell}(z)\phi_\alpha'(z)\right]+\frac{z^{2\ell-4}q_\alpha(z)}{\cW_{d,\ell}(z)}\left[\bar\omega^2-\bar k^2h_d(z)\right]\phi_\alpha(z)=0,\label{masterz}
\end{align}
where we have put $\phi(z)$ instead of $\phi(\sigma)$; the simple relation between $\sigma$ and $z$ (eq.~\ref{dimless}) allows one to easily change the variables. This equation can now be expanded near the \emph{worldvolume} horizon $\sigma_s$ (equivalently, $z=1$) to look for pole skipping points.

It is instructive to interpret \eqref{masterz}
as the equation of motion of an effective
lower-dimensional system. Introducing the
dimensionless worldvolume coordinates
\begin{align}
\tilde t&=\sigma_s\sqrt{1-v^2}\,\hat\tau
=\sigma_s t_{\rm p},
\qquad
\tilde{\mathbf y}=\sigma_s\mathbf y,
\end{align}
we can rewrite the induced metric \eqref{wvdiag} as
\begin{align}
\dd s_{\rm eff}^2
=-z^2h_d(z)\dd\tilde t^2
+\frac{z^{2\ell-2}}{\cD_{d,\ell}(z)}\dd z^2
+z^2\dd\tilde{\mathbf y}^{\,2}.
\label{effectivewvmetric}
\end{align}
Denoting this metric by $h^{\rm eff}_{ab}$, the actions of quadratic fluctuations become
\begin{align}
S_\alpha^{(2)}
=-\frac{\mathfrak N_\alpha}{2}
\int\dd^\ell\tilde\sigma\,
\sqrt{-h_{\rm eff}}\,
q_\alpha(z)h_{\rm eff}^{ab}
\partial_a\Phi_\alpha\partial_b\Phi_\alpha,
\label{effectivewvaction}
\end{align}
where
\begin{align}
\mathfrak N_\perp
=\mathcal T_{\rm def}\sigma_s^2,
\qquad
\mathfrak N_\parallel
=\frac{\mathcal T_{\rm def}\sigma_s^2}{1-v^2}.
\end{align}
The Fourier decomposition with respect to
$\tilde t$ and $\tilde{\mathbf y}$ reproduces
\eqref{masterz} exactly.

Thus, at the level of linearized displacement
fluctuations, the original higher-dimensional
background can be replaced by an effective
$\ell$-dimensional black-hole geometry with
polarization-dependent radial couplings.
The influence of the ambient plasma is encoded
in the functions $\cD_{d,\ell}(z)$ and $q_\alpha(z)$.
Equivalently, upon introducing
$\Psi_\alpha=\sqrt{q_\alpha}\Phi_\alpha$,
the fluctuation equation can be written as
\begin{align}
\left(\Box_{h_{\rm eff}}-M_\alpha^2(z)\right)
\Psi_\alpha=0,\qquad
M_\alpha^2(z)\equiv
\frac{\Box_{h_{\rm eff}}\sqrt{q_\alpha(z)}}
{\sqrt{q_\alpha(z)}}.
\end{align}
This representation is exact at quadratic order
and does not rely on a near-horizon approximation.
It does not, however, imply that the induced
geometry is a solution of lower-dimensional vacuum
Einstein gravity or that the defect constitutes
an autonomous equilibrium quantum field theory.

\subsection{Resonant points and horizon degeneracy}

Equation \eqref{masterz} defines a boundary-value problem labeled by the frequency $\bar{\omega}$ and by the momentum $\bar{k}$ tangent to the defect. When computing holographic correlation functions we ordinarily select the retarded solution for its regularity at the future (worldvolume) horizon, which in turn fixes one of the two local integration constants before the boundary data are imposed. But it may happen that this local condition does not in fact fix any parameters of the solution. The calculation naturally separates into two steps: the Frobenius indices locate the resonant frequencies, i.e. the frequencies at which the two branches of the solution are not independent, whereas the power series expansion of the equation written in coordinates regular at the future horizon determines whether the recursion relation for the unknown series coefficients at the resonant point is actually satisfied. Notice that here we discuss solely the non-uniqueness of the bulk solution, calling it ``resonance`` (between two independent branches); the closely related phenomenon of pole skipping proper (where the holographic 2-point correlation function is not unambiguously defined for special values of frequency and momentum) will be discussed in the next subsection (and we will find that resonance points at specific momentum values are indeed pole skipping points, as expected).\footnote{The exact relation between these two notions need not be simple or unique, see \cite{Natsuume:2019sfp,Natsuume:2026nrp}.}

To locate the resonant frequencies, we expand the coefficients of \eqref{masterz} at the worldvolume horizon $z=1$:
\begin{align}
&\cW_{d,\ell}(z)=\sqrt{\mathcal{C}d}(z-1)+\mathcal O\left(\left(z-1\right)^2\right),\quad h_d(z)=d(z-1)+\mathcal O\left(\left(z-1\right)^2\right)\label{wone}\\
&q_\perp(z)=1+2(z-1)+\mathcal O\left(\left(1-z\right)^2\right)\label{kperpser}\\
&q_\parallel(z)=\frac{\mathcal{C}}{d}+\left(2+\frac{(\ell-2)(d-2\ell)}{d}v^2\right)(z-1)+\mathcal{O}\left(\left(z-1\right)^2\right)\label{kparser}
\end{align}
Substituting the Frobenius series\footnote{We again keep the same label $\phi_\alpha$ in the new coordinate $x$.}
\begin{align}
\phi_\alpha(z)=(z-1)^\beta\sum_{m=0}^{\infty}b^{(\alpha)}_m(z-1)^m,\qquad b_0^{(\alpha)}\neq 0,
\end{align}
into \eqref{masterz} at lowest order gives the indicial equation
\begin{align}
\mathcal{C}\beta^2d+\bar\omega^2=0.
\end{align}
The solution for $\beta$ is the same for both polarizations, hence $\beta$ has no polarization index, i.e. $\beta^{(\perp)}=\beta^{(\parallel)}\equiv\beta$. The solution is
\begin{equation}
\beta_{\rm in/\rm out}=\mp\frac{\ii\bar\omega}{\sqrt{\mathcal{C}d}}=\mp\frac{\ii\omega}{4\pi T_{\rm wv}}.\label{betawv}
\end{equation}
These two branches correspond to the ingoing and outgoing modes on the worldvolume. For the retarded Green function we choose the minus sign, i.e. $\beta_{\rm in}$. The difference between the two indices $\beta_{\rm out}-\beta_{\rm in}$ becomes a positive integer at
\begin{align}
\omega_n=-2\pi\ii nT_{\rm wv},\qquad n\in\mathbb N.\label{resonancefreqs}
\end{align}
The momentum does not enter this condition because $h_d(z)=d(z-1)+\mathcal O((z-1)^2)$ vanishes at the horizon. This is also why the resonance condition by itself is not yet a pole skipping condition: the momentum appears in the regular (power-law) part of the near-horizon solution, and it is there that one must decide whether the ingoing solution remains unique.

To examine the power series expansion near-horizon, the singular ingoing factor should be factored out before expanding the equation. Following previous work on pole skipping \cite{PoleSkipScalar,PoleSkipFermi,Kim:2020ScalarVector}, we do this in the worldvolume Eddington-Finkelstein ingoing coordinates:
\begin{align}
v_{\rm EF}&=\hat\tau+r_*,&\frac{\dd r_*}{\dd\sigma}&=\frac{1}{\mathcal{H}(\sigma)},\label{coordef}
\end{align}
and write the fluctuation mode (\ref{Fourier}) in two equivalent forms
\begin{align}
\Phi_\alpha&=e^{-\ii\omega\hat\tau+\ii\mathbf k\cdot\mathbf y}\phi_\alpha(z)=e^{-\ii\omega v_{\rm EF}+\ii\mathbf k\cdot\mathbf y}\psi_\alpha(z),\label{phief}
\end{align}
so that the radial parts are related by
\begin{equation}
\phi_\alpha(z)=e^{-\ii\omega r_*(\sigma)}\psi_\alpha(z).
\end{equation}
Substituting (\ref{phief}) into \eqref{masterz} gives
\begin{equation}
\partial_z\left[q_\alpha\cW_{d,\ell}\psi_\alpha'\right]-2\ii\bar\omega z^{\ell-2}q_\alpha\psi_\alpha'-\ii\bar\omega\partial_z\left[z^{\ell-2}q_\alpha\right]\psi_\alpha-\bar k^2\frac{z^{2\ell-4}q_\alpha h_d}{\cW_{d,\ell}}\psi_\alpha=0.\label{EFEQmain}
\end{equation}
All coefficients in this equation have finite limits at $z=1$, so the ingoing solution at the horizon is represented by an ordinary Taylor series:
\begin{align}
\psi_\alpha(z)=a_0^{(\alpha)}+a_1^{(\alpha)}(z-1)+a_2^{(\alpha)}(z-1)^2+\ldots\label{psiser}
\end{align}
Now plugging in (\ref{psiser}) into (\ref{EFEQmain}) and denoting the coefficients of the expansions (\ref{kperpser}-\ref{kparser}) of $q_\alpha(z)$ by $q^{(\alpha)}_m$ ($m=0,1,\ldots$) we get
\begin{align}
q_\alpha\cW_{d,\ell}&=q_0^{(\alpha)}\sqrt{\mathcal{C}d}(z-1)+\mathcal O(\left(z-1\right)^2),\nonumber\\
\partial_z\left[z^{\ell-2}q_\alpha\right]\Big|_{z=1}
&=(\ell-2)q_0^{(\alpha)}+q_1^{(\alpha)}=\ell,\nonumber\\
\frac{z^{2\ell-4}q_\alpha h_d}{\cW_{d,\ell}}\Big|_{z=1}&=d\frac{q_0^{(\alpha)}}{\sqrt{\mathcal{C}d}}.
\end{align}
Collecting the terms of order zero in \eqref{EFEQmain} now gives
\begin{align}
q_0^{(\alpha)}\left(\sqrt{\mathcal{C}d}-2\ii\bar{\omega}\right)a_1^{(\alpha)}-\left(\ii\ell\bar{\omega}+d\frac{q_0^{(\alpha)}}{\sqrt{\mathcal{C}d}}\bar{k}^2\right)a_0^{(\alpha)}=0.\label{firsthorizoneq}
\end{align}
For generic $\bar{\omega}$, this equation determines $a_1^{(\alpha)}$ in terms of $a_0^{(\alpha)}$, which is the local statement of the fact that regularity leaves a one-dimensional space of ingoing solutions. At the first resonant frequency, however, the coefficient in front of $a_1^{(\alpha)}$ vanishes. This happens for
\begin{align}
\omega_\star&=-2\pi\ii T_{\rm wv},
\end{align}
i.e., for $\omega_1$ as defined in (\ref{resonancefreqs}). Eq.~(\ref{firsthorizoneq}) then reduces to
\begin{align}
\left(\frac{\ell\sqrt{\mathcal{C}d}}{2}
+\frac{dq_0^{(\alpha)}}{\sqrt{\mathcal{C}d}}
\bar{k}^2\right)a_0^{(\alpha)}=0.
\end{align}
At a generic momentum this condition forces
$a_0^{(\alpha)}=0$, so that the only regular solution
starts at linear order in $z-1$.
The resonance becomes a genuine degeneracy only when
the momentum is tuned so that the coefficient of
$a_0^{(\alpha)}$ vanishes as well:
\begin{align}
\bar{k}^2_\star=-\frac{\ell\cC}{2q_0^{(\alpha)}}.
\end{align}
For a transverse displacement (along $z_A$) and for longitudinal displacement (along $x$), this gives:
\begin{align}
k_{\perp,\star}^{2}=-\frac{\ell\cC}{2}\sigma_s^2,\qquad k_{\parallel,\star}^{2}
=-\frac{\ell d}{2}\sigma_s^2.\label{firstPSperppar}
\end{align}
Equivalently,
the corresponding momenta can be expressed in terms of the
worldvolume temperature
\begin{align}
k_{\perp,\star}^2
&=-\frac{2\ell}{d(1-v^2)}(2\pi T_{\rm wv})^2,
\qquad
k_{\parallel,\star}^2
=-\frac{2\ell}{\mathcal C(1-v^2)}(2\pi T_{\rm wv})^2.
\end{align}
These values coincide in the static limit, reflecting the restoration
of rotational symmetry in the normal directions, as well as on the
special locus $d=2\ell$, where the two fluctuation equations become
identical. Together with $\omega_\star=-2\pi iT_{\rm wv}$, they
identify the first pole skipping points in the two polarization sectors.
Higher-order points can be determined systematically using the
horizon recurrence relations developed in Appendix~\ref{app:recurrence}.

At the end of this subsection, we want to show that the resonant points -- the points where the equation of motion at some order becomes trivially satisfied -- correspond to the points where the solution is nonunique unless we specify the direction in the complex plane along which we approach the resonant point. For simplicity, we consider again the first pair of points. At these special points ($k_{\perp,\star}$ or $k_{\parallel,\star}$), the first horizon equation (\ref{firsthorizoneq}) becomes an identity, leaving $a_0^{(\alpha)}$ and $a_1^{(\alpha)}$ as independent regular data. The directional nature of the resulting ambiguity follows by approaching the point according to
\begin{align}
\ii\bar{\omega}&=\frac{\sqrt{\mathcal{C}d}}{2}+\ii\delta\bar{\omega},&\bar{k}^2&=\left(\bar{k}_\star\right)^2+\delta\bar{k}^2.
\end{align}
Keeping the leading variation of \eqref{firsthorizoneq} gives
\begin{align}
-2q_0^{(\alpha)}\delta\bar{\omega}\,a_1^{(\alpha)}-\left(\ell\delta\bar{\omega}-\ii\frac{\sqrt{d}q_0^{(\alpha)}}{\sqrt{\mathcal{C}}}\delta\bar{k}^2\right)a_0^{(\alpha)}=0,
\end{align}
or equivalently
\begin{align}
\frac{a_1^{(\alpha)}}{a_0^{(\alpha)}}=-\frac{\ell}{2q_0^{(\alpha)}}+\ii\frac{\sqrt{d}}{2\sqrt{\mathcal{C}}}\frac{\delta\bar{k}^2}{\delta\bar{\omega}}.\label{directionalhorizon}
\end{align}
The outcome is thus that the ratio of the two ingoing horizon coefficients near the resonant point depends on the slope of the trajectory in the $(\omega,k^2)$ plane. So far, this is all as usual for pole skipping solutions.

\subsection{Pole skipping in the CFT Green function}

The final piece of the standard pole skipping lore is to show that the local ambiguity of the solution at the resonant points is inherited by the boundary (field theory) Green function. Now we show this explicitly. A general formulation of the relation between
Frobenius resonance and the boundary
source-response ambiguity was recently developed
in \cite{Choun:2026Fuchsian}. Let $\psi_{(0)}^{(\alpha)}$ and $\psi_{(1)}^{(\alpha)}$ denote the two regular solutions at the special (resonance) point whose horizon data are, respectively, $\left(a^{(\alpha)}_0,a^{(\alpha)}_1\right)=(1,0)$ and $\left(a^{(\alpha)}_0,a^{(\alpha)}_1\right)=(0,1)$.  The general near-boundary expansion is
\begin{align}
\phi_a(\sigma)=\cA_a(\omega,k)\phi_{a,S}(\sigma)+\cB_a(\omega,k)\phi_{a,V}(\sigma).\label{UVgeneral}
\end{align}
Here $\phi_{a,S}$ and $\phi_{a,V}$ are the leading (source) and subleading (VEV) branches, while their coefficients $\cA_a(\omega,k)$ and $\cB_a(\omega,k)$ are the defect displacement source and the force-density response (formally the renormalized radial canonical momentum), respectively. A solution selected by a particular approach direction is proportional to
\begin{align}
\psi_{(0)}+\eta\psi_{(1)},\qquad\eta\equiv\frac{a^{(\alpha)}_1}{a^{(\alpha)}_0},
\end{align}
and consequently, the ratio of leading and subleading branches which determines the Green function reads
\begin{align}
\frac{\cB}{\cA}=\frac{\cB_0+\eta\cB_1}{\cA_0+\eta\cA_1}.
\end{align}
The source and response branches form a basis of asymptotic data for the second-order radial equation, and therefore
\begin{align}
\cA_0\cB_1-\cA_1\cB_0\neq 0.
\end{align}
The response-to-source ratio is thus a nonconstant M\"obius function of $\eta$, while \eqref{directionalhorizon} makes $\eta$ a function of the direction of approach. This proves that \eqref{firstPSperppar} defines genuine momentum-resolved pole skipping points for the correlation function of an extended defect. One might worry that a finite local counterterm that changes the response as
\begin{align}
\cB\longrightarrow\cB+\mathcal P(\omega,k^2)\cA
\end{align}
may shift the direction associated with the zero. The resolution is that, even though it can shift the position of a zero of $G_R$, it does not change the pole direction, which is still given by $\cA=0$. Therefore, the counterterm $\mathcal{P}$ cannot remove the non-uniqueness of the limiting Green function.

The analysis of higher resonances proceeds along the same lines, using
the near-horizon expansion of the fluctuation equations. At the $n$-th
resonant frequency,
\begin{align}
\bar\omega_n=-\frac{\ii n\sqrt{\mathcal Cd}}{2},\label{eq:omegan}
\end{align}
the equation at order $x^{n-1}$ no longer determines the coefficient
$a_n^{(\alpha)}$. Instead, the equations at orders $x^0$ through
$x^{n-1}$ form a closed homogeneous system for the lower-order
coefficients $a_0^{(\alpha)},\ldots,a_{n-1}^{(\alpha)}$.
Following the notation introduced in Appendix~\ref{app:recurrence},
this system can be written as
\begin{align}
M_{(n)}^{(\alpha)}\left(\bar k^2\right)
\begin{pmatrix}
a_0^{(\alpha)}\\
a_1^{(\alpha)}\\
\vdots\\
a_{n-1}^{(\alpha)}
\end{pmatrix}=0.
\end{align}
For generic momenta, this system admits only the trivial solution,
so the regular near-horizon expansion begins at order $x^n$.
An additional independent regular solution becomes possible when
the matrix is singular, namely when
\begin{align}
\det M_{(n)}^{(\alpha)}\left(\bar k^2\right)=0.\label{eq:kn}
\end{align}
As shown in Appendix~\ref{app:recurrence}, the momentum-dependent
part of this matrix is lower triangular, with diagonal entries
$-\bar k^2R_0^{(\alpha)}$, where
\begin{align}
R_0^{(\alpha)}
\equiv\frac{q_0^{(\alpha)}\sqrt d}{\sqrt{\mathcal C}}
\neq 0,
\qquad
q_0^{(\alpha)}\equiv q_\alpha(1).
\end{align}
Consequently, its determinant has the form
\begin{align}
\det M_{(n)}^{(\alpha)}\left(\bar k^2\right)
=\left(-R_0^{(\alpha)}\right)^n\bar k^{2n}
+\text{lower powers of }\bar k^2.
\label{degreepoly}
\end{align}
The determinant is therefore a polynomial of degree exactly $n$ in
$\bar k^2$, yielding $n$ candidate pole skipping momenta in each
polarization sector, counted with complex multiplicities. More generally, the information contained in higher-order
pole skipping points has been used to reconstruct quasinormal
spectra \cite{GrozdanovLemutPedraza:2023}, and algebraic
relations among pole skipping points have been investigated
in \cite{LuRanWu:2026}.
The rank of the horizon matrix can in fact be
determined at every determinant root.
Defining $w_1=\sqrt{d\cC}$, the superdiagonal
entries at the $n$-th resonance are
\begin{align}
\mathcal M_{N,N+1}
=(N+1)q_0^{(\alpha)}w_1(N+1-n),
\qquad N=0,\ldots,n-2.
\end{align}
These entries are nonzero throughout the physical
parameter range. The submatrix formed by the
first $n-1$ rows and last $n-1$ columns is
therefore lower triangular with nonzero diagonal,
implying
\begin{align}
\operatorname{rank}M_{(n)}^{(\alpha)}\geq n-1.
\end{align}
At every determinant root, its rank is consequently
exactly $n-1$, and the space of regular horizon
solutions is two-dimensional.

To examine the directional ambiguity, introduce
$\lambda=\ii\bar\omega$ and $\kappa=\bar k^2$.
Near the $n$-th resonance, the first $n-1$
recurrence equations determine
$a_j=F_j(\lambda,\kappa)a_0$ for $1\leq j<n$,
with analytic functions $F_j$. The remaining
resonant equation takes the form
\begin{align}
-2nq_0^{(\alpha)}(\lambda-\lambda_n)a_n
+\mathfrak F_n(\lambda,\kappa)a_0=0,
\end{align}
where $\lambda_n=nw_1/2$ and
$\mathfrak F_n(\lambda_n,\kappa)$ is proportional
to $\det M_{(n)}^{(\alpha)}(\kappa)$ by a nonzero
factor independent of $\kappa$. If $\kappa_*$ is a root of multiplicity $m$,
then locally
\begin{align}
\mathfrak F_n
=b\,\delta\lambda+c_m(\delta\kappa)^m+\cdots,
\qquad c_m\neq0.
\end{align}
It follows that trajectories
$\delta\lambda=s(\delta\kappa)^m$ with different
nonzero values of $s$ select different limiting
values of $a_n/a_0$. The invertible map between
independent horizon data and boundary source and
response coefficients then implies a nonunique
limiting Green function, same as at the first resonance.
Thus, every determinant root corresponds to
pole skipping ambiguity for an extended defect.
For repeated roots, the ambiguity may require
higher-order approach trajectories rather than
ordinary linear slopes. Finally, for $p=1$, each nonzero root of $k^2$
corresponds to two momenta, $k=\pm\sqrt{k^2}$, whereas for $p>1$
it defines the complex momentum locus
$\mathbf k\cdot\mathbf k=k^2$.

\section{Correlation functions}

\subsection{General framework}

Physical defect correlators depend on the frequency and on the tangential momentum. In arbitrary dimension and codimension, the longitudinal and transverse  radial equations are different, so their source-to-response ratios must be denoted separately. The simple exact relation between the two sectors survives only for $v=0$ or on the locus $d=2\ell$.

We begin with the ultraviolet expansion. Since
\begin{align}
\mathcal H(\sigma)&=\sigma^2\sqrt{1-v^2}\left(1+\cdots\right),&K_\perp(\sigma)&=\sigma^2,& K_\parallel(\sigma)&=\frac{\sigma^2}{1-v^2}\left(1+\cdots\right),
\end{align}
the leading asymptotic equation can be packaged into the same form in both sectors:
\begin{align}
\partial_\sigma\left(\sigma^{\ell+2}\phi_a'\right)+\sigma^{\ell-2}\Omega^2\phi_a=0+\text{subleading terms},\qquad\Omega^2\equiv\frac{\omega^2}{1-v^2}-k^2.\label{UVeq}
\end{align}
The general solution is of the form (\ref{UVgeneral}). From (\ref{UVeq}), the two independent branches are
\begin{align}
\phi_{a,S}(\sigma)&=1+\frac{\Omega^2}{2(\ell-1)\sigma^2}+\cdots\nonumber\\
\phi_{a,V}(\sigma)&=\frac{1}{\sigma^{\ell+1}}\left(1+\cdots\right).\label{UVbasis}
\end{align}
The local source terms up to the normalizable
order can be determined from the leading
asymptotic equation. Writing their power-series
part as $\phi_{a,S}=\sum_m a_m\sigma^{-2m}$,
one obtains\footnote{For odd $\ell$, the
denominator in \eqref{UVrecurrence} vanishes at
$m=(\ell+1)/2$, and a logarithmic term
$\sigma^{-(\ell+1)}\log(\sigma/\mu_{\rm ren})$
generically appears, with $\mu_{\rm ren}$ a
subtraction scale. The recurrence does not apply
at this logarithmic order or to arbitrary higher
orders of the full finite-temperature equation.}
\begin{align}
a_m=\frac{\Omega^2}{2m(\ell+1-2m)}a_{m-1}.\label{UVrecurrence}
\end{align}
The conformal dimension follows directly from these exponents. Defining the asymptotically canonical field $\Psi_a=\sigma\Phi_a$, one finds an effective AdS${}_\ell$ mass $m_{\rm eff}^2=\ell$, so that
\begin{align}
\Delta(\Delta-\ell+1)=\ell,\qquad\Delta_{\rm disp}=\ell=p+2.\label{dispdim}
\end{align}
This is an ultraviolet statement on the displacement operator. The coordinate displacement need not be a canonical scalar with constant mass throughout the full moving geometry. This dimension agrees with the displacement Ward identity, which fixes the displacement dimension to be greater by one than the spacetime dimension of the defect \cite{Billo:2016cpy,BachasChen:2024}.

The on-shell quadratic action is given by the boundary term:
\begin{align}
S_{a,{\rm on-shell}}^{(2)}=
-\frac{\mathcal T_{\rm def}}{2}
\int\frac{\dd\omega}{2\pi}\frac{\dd^pk}{(2\pi)^p}\,\phi_a(-\omega,-\mathbf k,\sigma)\sigma^pK_a(\sigma)\mathcal H(\sigma)\phi_a'(\omega,\mathbf k,\sigma)\bigg\vert_{\sigma=\Lambda}.\label{onshellgeneral}
\end{align}
For the transverse sector we have
\begin{align}
\sigma^pK_\perp\mathcal H=\sqrt{1-v^2}\,\sigma^{\ell+2}+\cdots,
\end{align}
whereas for the longitudinal sector,
\begin{align}
\sigma^pK_\parallel\mathcal H=\frac{\sigma^{\ell+2}}{\sqrt{1-v^2}}+\cdots.
\end{align}
Following the standard holographic renormalization
of probe branes \cite{KarchOBannonSkenderis:2006,
SkenderisVanRees:2009}, the leading local divergence
is removed by the counterterm
\begin{align}
S_{a,{\rm ct}}=-\frac{\mathcal T_{\rm def}c_a}{2(\ell-1)}\Lambda^{\ell-1}\int\frac{\dd\omega}{2\pi}\frac{\dd^pk}{(2\pi)^p}\,
\Phi_a(-\omega,-\mathbf k)\left(\frac{\omega^2}{1-v^2}-k^2\right)\Phi_a(\omega,\mathbf k),\label{leadingct}
\end{align}
where
\begin{align}
c_\perp=\sqrt{1-v^2},\qquad c_\parallel=\frac{1}{\sqrt{1-v^2}}.
\end{align}
For $\ell\geq3$ this is not the complete counterterm action. Further local higher-derivative counterterms remove divergences proportional to $\Lambda^{\ell-3}\Omega^4$, $\Lambda^{\ell-5}\Omega^6$ and so on, and for odd $\ell$ the final term is logarithmic. Finite local analytic terms remain scheme dependent.

We use the standard convention in which the displacement source couples to minus the force-density operator. With this convention $\operatorname{Im}G_R(\omega,k)<0$ for positive real $\omega$. After complete holographic renormalization, the nonlocal parts of the retarded Green functions are
\begin{align}
G_{R,{\rm nonlocal}}^\perp(\omega,k)&=-(\ell+1)\mathcal T_{\rm def}\sqrt{1-v^2}\,\frac{\cB_\perp(\omega,k)}{\cA_\perp(\omega,k)},\label{Gperp}\\
G_{R,{\rm nonlocal}}^\parallel(\omega,k)&=-\frac{(\ell+1)\mathcal T_{\rm def}}{\sqrt{1-v^2}}\frac{\cB_\parallel(\omega,k)}{\cA_\parallel(\omega,k)}.\label{Gpar}
\end{align}
Local analytic terms must be added according to the chosen renormalization scheme. On the locus $d=2\ell$ the two radial equations coincide, and therefore
\begin{align}
\frac{\cB_\parallel}{\cA_\parallel}
=
\frac{\cB_\perp}{\cA_\perp}.
\end{align}
The nonlocal parts then satisfy
\begin{align}
G_{R,{\rm nonlocal}}^\parallel(\omega,k)=\frac{1}{1-v^2}G_{R,{\rm nonlocal}}^\perp(\omega,k).\label{gamma2relation}
\end{align}
The full correlators obey the same relation in a common scheme in which the longitudinal local terms are chosen to be $1/(1-v^2)$ times the transverse ones. Away from $v=0$ and $d=2\ell$, no exact all-frequency proportionality exists.

The locus $d=2\ell$ is particularly interesting from
the perspective of an effective thermal description
of the moving defect. In this case,
\begin{align}
\cD_{d,\ell}(z)&=z^d-1,\qquad
q_\parallel(z)=q_\perp(z)=z^2,
\nonumber\\
\cW_{d,\ell}(z)&=z^\ell h_d(z).
\end{align}
Consequently, the dimensionless induced metric
\eqref{effectivewvmetric} reduces to
\begin{align}
\dd s_{\rm eff}^2
=-z^2h_d(z)\dd\tilde t^2
+\frac{\dd z^2}{z^2h_d(z)}
+z^2\dd\tilde{\mathbf y}^{\,2},
\label{specialeffectivegeometry}
\end{align}
and the common fluctuation equation becomes
\begin{align}
\partial_z\left[z^{\ell+2}h_d(z)\phi'\right]
+\frac{z^{\ell-2}}{h_d(z)}
\left[\bar\omega^2-\bar k^2h_d(z)\right]\phi=0.
\label{specialeffectiveequation}
\end{align}
Both the dimensionless geometry and the fluctuation
equation are now independent of the defect velocity.
The simplification of the induced geometry on this
dimensional locus was already observed in
\cite{JaniszewskiKarch:2011}.

In terms of the defect proper time, this geometry
coincides with that of a static probe defect in
the same class of backgrounds, with horizon radius
$\sigma_s$ and temperature
\begin{align}
T_{\rm eff}
=T(1-v^2)^{-1/d}
=\frac{d\sigma_s}{4\pi},
\qquad d=2\ell.
\end{align}
The remaining relative normalization of the
longitudinal and transverse quadratic actions
can be removed by expressing the longitudinal
displacement in the rest-frame normalization,
$\Phi_\parallel^{\rm rest}=\Phi_\parallel/\sqrt{1-v^2}$.
Thus, on this special locus, the complete linearized
displacement problem is equivalent to that of a
static defect at the proper effective temperature.
This includes the full dimensionless pole skipping
spectrum, rather than only its first resonance.


\subsection{Numerics}

\begin{figure}[htbp]
\centering
\includegraphics[width=.99\textwidth]{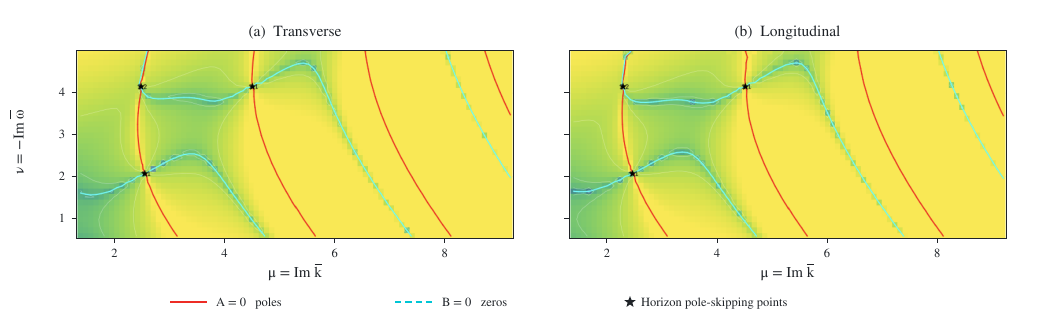}
\caption{The retarded displacement correlators
$G_R^\alpha(\omega,k)$ for $\alpha=\perp$
(transverse-normal sector, (a)) and
$\alpha=\parallel$ (velocity-longitudinal sector, (b)),
for parameter values $d=4$, $\ell=3$, $v=0.4$,
and $T=1$.
The horizontal and vertical axes correspond to
$\mu=\mathrm{Im}\,\bar{k}$ and
$\nu=-\mathrm{Im}\,\bar{\omega}$, respectively,
with the dimensionless variables defined in
\eqref{dimless}.
The zeros of the numerator $\mathcal{B}_\alpha$
are denoted by cyan dashed curves, while the
zeros of the denominator $\mathcal{A}_\alpha$,
corresponding to the poles of the propagator,
are denoted by solid red curves.
The black markers indicate the analytically
predicted pole skipping points obtained from
the horizon recurrence relations up to $n=2$.
\label{fig:ps}}
\end{figure}

As we have already said (and as could be expected), the full correlation function can only be found numerically. The full structure is complicated already for $p=1$, i.e., for a string (see the various regimes in \cite{Gubser:2006nz}). We therefore resort to the numerical solution of the brane equation of motion (\ref{masterphi}). For each direction (parallel and transverse) the retarded propagator is of the form $\mathcal{B}_\alpha/\mathcal{A}_\alpha$ ($\alpha\in\lbrace\perp,\parallel\rbrace$), and pole skipping points are given by the intersection of the curve $\mathcal{A}_\alpha(\omega,k)=0$ and the curve $\mathcal{B}_\alpha(\omega,k)=0$. This is shown in fig.~\ref{fig:ps}: the intersections of the two curves, denoted by black crosses, are just the pole skipping points. The distribution of points is the same as predicted by the analytic results (\ref{eq:omegan}): the pole-skipping points form horizontal lines along fixed $\Im\omega_n=-2\pi T_{\mathrm{wv}}n$ values, and the $\omega_n$-line contains $n$ different points along the $\Im k_n$ axis, in accordance with the relation (\ref{eq:kn}) and the usual situation that the $n$-th value of $\omega_*$ for pole skipping points corresponds to $n$ different $k_*$ values.

The above behavior prompts an interesting question: is there a dual CFT interpretation where $\omega$ and $k$ correspond to energy and momentum in some field theory? In the next subsection, we will offer a positive answer, although more remains to be done to provide a definite explanation.
 
\subsection{CFT interpretation}
We now argue that $G_R^{\perp}$ and $G_R^{\parallel}$ computed above are the retarded 2-point functions of the displacement operator of a defect in the dual CFT. In our bottom-up model, the brane that we are studying is specified by its tension and by the surface $\Sigma$ on which it reaches the boundary: $x=vt, z^A=0,$ extended along $t$ and $\mathbf y\in \mathbb R^p.$ According to the holographic dictionary, prescribed asymptotic boundary conditions constitute external data for the dual field theory, so a bulk brane, anchored on a boundary surface $\Sigma$ corresponds to a modification of field theory localized on $\Sigma$ - namely insertion of an extended defect operator. The best-known
example is the open string ending on the AdS boundary, which is dual to a heavy quark \cite{Maldacena_1998}; as already mentioned, a trailing string describes a heavy quark moving through thermal plasma \cite{GubserDragForce}.
In a similar manner, a brane with $\ell =p+2$ dimensional worldvolume is dual to a heavy defect with $p$ spatial dimensions \cite{JaniszewskiKarch:2011,FuiniKarch:2012}. Moreover, at $T=0$  and at the rest, the induced geometry \eqref{wvdiag} is $\text{AdS}_{\ell}$, whose isometries, together with rotations of $c$ normal directions form $SO(2,p+1)\times SO(c),$ namely the symmetry group of a flat conformal defect \cite{Billo:2016cpy}. Hence, our setup is a conformal defect at finite temperature \cite{Barrat:2024aoa,Li:2026udh} set in motion. A static line defect was modeled holographically in the recent work \cite{Giombi:2026kdz} - the difference from our setup is that the string is not trailing, i.e., the defect is not moving.

The identification of the brane with the defect also tells us which field theory operator our correlators involve. A theory with a defect depends on its position. Let, $X^i(t,\mathbf y)$ denote the position of the defect in the normal directions $x^i=(x,z^A).$ The response of the theory to a change of this position defines a local operator - the displacement operator $D_i(t,\mathbf y)$ \cite{Billo:2016cpy}:
\begin{equation}
    \delta S= \int dt d^py\  \delta X^i(t,\mathbf{y})D_i(t,\mathbf y).\label{DefectSource}
\end{equation}
As the translations along the defect remain the symmetries of the theory, while those normal to it are broken, the same operator also appears in the Ward identity
\begin{equation}
    \partial_{\mu}T^{\mu a} =0 \qquad \partial_{\mu}T^{\mu i}= - \delta^{(c)}(x_{\perp}-X^i)D^i(t,\mathbf y),
\end{equation}
where $a$ labels directions along defect.\footnote{In general the right-hand side contains an additional term $\partial_k\delta^{(c)}(x_\perp-X)\,\lambda^{[ik]}$, associated with rotations of the normal directions \cite{Billo:2016cpy}. This does not play role here.} In other words, $D^i$ is the force per unit volume exerted by the medium on the defect. The conformal dimension of this operator is easily deduced from this Ward identity: the stress tensor has dimension $d$ and the delta function has dimension $c$ so $\Delta_D = d+1-c=p+2.$

From the bulk point of view, the position of the defect is exactly the boundary condition for the embedding of the brane. Indeed, as $\xi'(\sigma)\to 0$ at the boundary, then the gauge invariant field \eqref{GIcomb} reduces to $\Phi_{||} = \delta x-v\delta t,$ while \eqref{GIz} is still $\Phi_{A} = \delta z_A,$ and so we can understand them as displacements of the defect normal to its worldvolume. The renormalized on-shell action of the brane, regarded as a functional of this boundary condition, then generates the correlation functions of the operator sourced by it, which for us, by \eqref{DefectSource}, is exactly $D_i.$ Moreover, as the variation of the on-shell action with respect to its boundary data is the canonical momentum conjugate to the radial evolution, we have
\begin{equation}
    \langle D_I(t,\mathbf y)\rangle = \frac{\delta S}{\delta X^I(t,\mathbf y)} = \pi_I^{\sigma } = \frac{\partial \mathcal L}{\partial(\partial_{\sigma}X^I)}.
\end{equation}
For the background \eqref{ansatzdrag} this is $\langle D_x \rangle = -\mathcal T_{\rm def} \Pi_{\xi}$ the drag force per unit volume. For the fluctuations, from \eqref{onshellgeneral}, we have that $\delta \langle D_{\alpha}\rangle = -\mathcal T_{\rm def}(\sigma^pK_{\alpha}\mathcal H\phi'_{\alpha})|_{\sigma=\Lambda},$ which is linear in boundary value of $\phi_{\alpha}.$ Therefore, with the infalling boundary conditions, the second functional derivative of the on-shell action with respect to the position of the defect is the retarded $2$-point function of the displacement operator
\begin{equation}
    \delta\langle D^I\rangle(\omega,\mathbf k) = G^{IJ}_R(\omega,\mathbf k)\delta X_J(\omega,\mathbf k).
\end{equation}
The velocity breaks the rotations of the normal space, $SO(c)\to SO(c-1),$ and so $D^I$ splits into singlet $D_x$ and a vector $D_A$ which are the two polarization sectors $G^{xx}_R = G^{\parallel}_R$ and $G^{AB}_R = \delta^{AB}G^{\perp}_{R}.$ Finally, $D_I(t,\mathbf y)$ is a local operator on the defect, and the translations along $\mathbf y$ are unbroken, so $\mathbf k$ in \eqref{Fourier} is the momentum along the defect. 

While it would be interesting to perform a quantitative match of the bulk calculations to the defect CFT correlators, it is not an easy task and is beyond the scope of this work. The reason is that, since there is a drag force, i.e., dissipation, we ought to compute the thermal defect CFT correlator in nonequilibrium steady state. This is an open problem, quite nontrivial, and we leave it for further study.

\section{Discussion}

The picture of pole skipping for a moving defect of dimension $p\geq 1$ in the background of an AdS black hole in arbitrary spacetime dimension is quite clean. The induced worldvolume geometry possesses a genuine horizon, characterized by a temperature different from the black hole horizon temperature. The physical fluctuation problem is organized by this worldvolume black-hole geometry. Once the gauge-invariant content of the embedding fluctuations is identified correctly, one finds one displacement mode along the velocity in normal space, $c-1$ transverse-normal modes and no independent radial or defect-tangential embedding modes.

The two main take home messages are the role of the worldvolume horizon and the role of the momentum $k$. The correct locus on which to look for skipped poles is the horizon of the induced metric, whose temperature differs from the black hole horizon temperature. Additionally, as in our setup we have non-zero drag, our setup corresponds to non-equilibrium state; it would be interesting to see how far one can carry the connection of pole skipping to off-equilibrium correlation functions in defect CFTs. The role of the momentum is crucial in order to have pole skipping at all: with just $\omega$ as a single tuning variable it would not be possible to put both the numerator and denominator to zero.

The pole skipping for extended defects differs essentially from the particle case. The frequencies $\omega_n=-2\pi\ii nT_{\rm wv}$ are universal Frobenius resonances, but resonance does not by itself imply an extra regular horizon solution. For an extended defect, tangential momentum enters the regular horizon equations and cancels the first resonant obstruction. The horizon datum then depends on the approach direction in the physical $(\omega,k^2)$ plane, giving genuine first-resonance pole skipping. At the $n$-th resonance the exact horizon determinant is a degree-$n$ polynomial in $k^2$, so there are $n$ candidate values counting multiplicity. This algebraic statement is exact, but a universal all-order pole skipping theorem would additionally require control of the rank and directional-limit structure at every root, particularly on loci where roots merge.

The particle endpoint remains a useful limiting check. When $p=0$, the physical tangential momentum disappears and the first resonance is obstructed. In the further special case $d=2$, the induced two-dimensional geometry is exactly AdS${}_2$ and the displacement maps to a scalar of dimension $\Delta=2$. The familiar enlarged $(\omega,\Delta)$ pole skipping structure then reappears, although the fixed one-variable endpoint correlator remains regular. This endpoint phenomenon is logically distinct from the genuine $(\omega,k^2)$ pole skipping of an extended defect.

The scope of the probe limit can also be estimated. A radially varying effective tension $\mathcal V(\sigma)$ would modify the horizon derivative 
and would therefore change the temperature and the pole skipping data. Worldvolume gauge fields can replace the induced metric
by an open-string metric
\cite{KimShockTarrio:2011,Kundu:2015}, while Wess--Zumino
terms and nontrivial internal embeddings can mix the
fluctuation sectors. In this context, it would be
interesting to extend our analysis beyond geometric
embedding fluctuations, taking into account the more
general structure of pole skipping in holographic theories
with gauge symmetries and fermionic fields
\cite{WangPan:2023,NingWangWang:2023}. The formulas derived here apply to the minimal constant-tension Nambu-Goto defect and should be generalized anew in each such extension. In addition, as $v\to1$ the induced horizon approaches the AdS boundary and the drag-force density diverges as $(1-v^2)^{-\ell/d}$, so the probe approximation may fail before the strict ultrarelativistic limit is reached.

Our results can be related to the work of
\cite{Banerjee:2018twd,BanerjeeKunduPoojary:2019,Giombi:2022pas}, where four-point functions
of fluctuations of an open string with an AdS$_2$
worldsheet were studied. In particular, the authors
demonstrated that the corresponding out-of-time-order
correlators exhibit maximal Lyapunov growth, which
can be understood from the high-energy scattering
of fluctuations near the worldsheet horizon.
An important feature of this result is that chaotic
behavior emerges from the dynamics of the string
fluctuations without the need for dynamical gravity
on the worldsheet.

In our setup, the induced worldvolume horizon
plays a similar role in determining the characteristic
frequency scale of the displacement fluctuations.
In particular, the spacing between consecutive
pole skipping frequencies is set by $2\pi T_{\rm wv}$,
rather than by the temperature of the surrounding
thermal plasma. This naturally raises the question
of whether the same effective temperature also
governs chaotic dynamics on the moving defect.

However, the pole skipping points found in this work
lie in the lower half of the complex frequency plane
and originate from the degeneracy of the linearized
fluctuation equations at the worldvolume horizon.
They therefore do not provide a direct determination
of the Lyapunov exponent or the butterfly velocity.
It would be particularly interesting to investigate
whether the displacement operators exhibit chaotic
growth with a Lyapunov exponent
$\lambda_L=2\pi T_{\rm wv}$, and how such growth
propagates along the spatial directions of the
extended defect. Establishing this connection
requires an independent calculation of the
out-of-time-order four-point functions, taking into
account the nonlinear interactions of the worldvolume
fluctuations. We leave this question for future work.
\acknowledgments

We are grateful to Sa\v{s}o Grozdanov and Mile Vrbica for stimulating discussions. The work on Sections 2-5 was supported by Russian Science Foundation Grant No.~24-72-10061 and performed at Steklov Mathematical Institute of Russian Academy of Sciences (Dmitry Ageev, Mihailo \v{C}ubrovi\'c). Work at the Institute of Physics Belgrade is funded by the Ministry of Education, Science and Technological Development. Delta ITP consortium, a program of the Netherlands Organization for Scientific Research (NWO) is funded by the Dutch Ministry of Education, Culture and Science (OCW).

\appendix

\section{All-order horizon recurrence and the second resonance}
\label{app:recurrence}

In this appendix we give the exact regular-horizon recurrence used in the main text. In ingoing Eddington--\allowbreak Finkelstein coordinates, equation \eqref{EFEQmain} reads
\begin{align}
0
={}
\frac{\dd}{\dd z}
\left[
 q_a(z)\cW_{d,\ell}(z)\psi_a'(z)
\right]
-
2\ii\bar\omega z^{\ell-2}q_a(z)\psi_a'(z)
-
\ii\bar\omega
\left[z^{\ell-2}q_a(z)\right]'\psi_a(z)
-
\bar k^2
\frac{z^{2\ell-4}q_a(z)h_d(z)}{\cW_{d,\ell}(z)}
\psi_a(z).
\label{EFEQ}
\end{align}
Now we introduce the expansions
\begin{align}
P_a(z)&\equiv q_a(z)\cW_{d,\ell}(z)=\sum_{m=1}^\infty P_m(z-1)^m\nonumber\\
S_a(z)&\equiv z^{\ell-2}q_a(z)=\sum_{m=0}^\infty S_m(z-1)^m\nonumber\\
R_a(z)&\equiv\frac{z^{2\ell-4}q_a(z)h_d(z)}{\cW_{d,\ell}(z)}=\sum_{m=0}^\infty R_m(z-1)^m,
\end{align}
and
\begin{align}
\psi_a(z)=\sum_{j=0}^\infty a_j(z-1)^j.\end{align}
At order $(z-1)^N$, equation \eqref{EFEQ} takes the form
\begin{align}
\sum_{j=0}^{N+1}
\mathcal M_{Nj}(\ii\bar{\omega},\bar{k}^2)a_j=0,\label{matrixrecurrence}
\end{align}
where (for $1\leq j\leq N+1$)
\begin{align}
\mathcal M_{N0}&=-\ii\bar{\omega}(N+1)S_{N+1}-\bar{k}^2R_N\label{Mzero}\\
\mathcal M_{Nj}&=j(N+1)P_{N+2-j}-\ii\bar{\omega}(N+j+1)S_{N+1-j}-\bar{k}^2R_{N-j}\Theta(N-j)\label{Mgeneral}
\end{align}
At the $n$-th resonance $\bar\omega_n=-\ii nw_1/2$, the coefficient of $a_n$ in the equation with $N=n-1$ vanishes identically. The remaining $n$ equations for $a_0,\ldots,a_{n-1}$ define the finite matrix
\begin{align}
M_a^{(n)}(\kappa)=\left.\left(\mathcal M_{Nj}\right)\right|_{N,j=0,\ldots,n-1;\bar{\omega}=\bar{\omega}_n}.
\end{align}
A second regular horizon solution can appear only when
\begin{align}
\det M_a^{(n)}(\kappa)=0.\label{detcriterion}
\end{align}
The momentum-dependent part of $M_a^{(n)}$ is lower triangular and all of its diagonal entries are $-\bar{k}^2R_0$. Therefore
\begin{align}
\det M_a^{(n)}\left(\bar{k}^2\right)=(-R_0)^n\bar{k}^{2n}+\text{lower powers of }\bar{k}^2,
\end{align}
with $R_0=dq_0/w_1\neq0$, where $q_0 \equiv q_a(1)$. The determinant is exactly a degree-$n$ polynomial in $\bar{k}^2$. Its roots are candidate pole skipping values, counting multiplicity. For a simple root with rank $n-1$, the local regular solution space generically increases by one; repeated roots and higher corank require a separate expansion.

At the first resonance we have
\begin{align}
M_a^{(1)}(\bar{k}^2)=-\frac{\ii\omega_1}{2}S_1-\bar{k}^2R_0,
\end{align}
and \eqref{detcriterion} reproduces the results from the main text. We now record the complete second resonance result. We introduce
\begin{align}
u\equiv\frac{2\ell(2\ell-1)-(1-v^2)(2\ell-d)(2\ell-d-1)-(d+1)\cC}{4\cC}.\label{udef}
\end{align}
At $\bar{\omega}_2$, the resonance matrix is
\begin{align}
M_a^{(2)}
=
\begin{pmatrix}
-\ii\omega_2S_1-\bar{k}^2R_0
&
-\ii\omega_2q_0
\\[2mm]
-2\ii\omega_2S_2-\bar{k}^2R_1
&
2P_2-3\ii\omega_2S_1-\bar{k}^2R_0
\end{pmatrix}.
\label{Mtwo}
\end{align}
For the transverse sector, the required coefficients are
\begin{align}
q_0
&=
1,
&
S_1
&=
\ell,
&
S_2
&=
\frac{\ell(\ell-1)}{2},
\nonumber\\
P_2
&=
\ii\omega_2(u+2),
&
R_0
&=
\frac{d}{\ii\omega_2},
&
R_1
&=
\frac{d}{\ii\omega_2}
\left[
\frac{4\ell-d-5}{2}-u
\right].
\end{align}
Defining $y_\perp=\bar{k}^2/\cC$, the determinant becomes
\begin{align}
\det M_\perp^{(2)}
=
d\cC
\left[
y_\perp^2+\alpha_\perp y_\perp+\beta_\perp
\right],
\end{align}
where
\begin{align}
\alpha_\perp
&=
\frac{
d(\ell+d-1)
+\frac12v^2(2\ell-d)(3\ell+2d-2)
}{\cC},
\label{alphaperp}
\\
\beta_\perp
&=
\frac{
\ell\left[
d(d-2)
+v^2(2\ell-d)(\ell+d-2)
\right]
}{\cC}.
\label{betaperp}
\end{align}
Therefore, the two transverse-normal candidate values are
\begin{align}
\bar k_{\perp,\pm}^{\,2}
=
\frac{\cC}{2}
\left[
-\alpha_\perp
\pm
\sqrt{\alpha_\perp^2-4\beta_\perp}
\right].
\label{k2perproots}
\end{align}
The discriminant can be negative in parts of parameter space, in which case the two roots in $k^2$ form a complex-conjugate pair. It can also vanish on isolated loci, where the two roots merge and the simple-root directional analysis must be refined.

For the velocity-longitudinal sector, the required coefficients are
\begin{align}
q_0
&=
\frac{\cC}{d},
&
S_1
&=
\ell,
\nonumber\\
S_2
&=
\frac{\ell}{6d}
\left[
3d(\ell-1)
+v^2(d-\ell)(d-2\ell)
\right],
\nonumber\\
P_2
&=
\ii\omega_2
\left[
\frac{\cC}{d}u
+2
+\frac{(\ell-2)(d-2\ell)}{d}v^2
\right],
\nonumber\\
R_0
&=
\frac{\cC}{\ii\omega_2},
&
R_1
&=
\frac{\cC}{\ii\omega_2}
\left[
u+\frac{d-3}{2}
\right].
\end{align}
Defining $y_\parallel=\bar{k}^2/d$, one obtains
\begin{align}
\det M_\parallel^{(2)}
=
d\cC
\left[
y_\parallel^2+\alpha_\parallel y_\parallel+\beta_\parallel
\right],
\end{align}
with
\begin{align}
\alpha_\parallel
&=
\ell+d-1
+
\frac{v^2(2\ell-d)(\ell+2d-2)}{2d},
\label{alphapar}
\\
\beta_\parallel
&=
\frac{\ell\cC}{3d^2}
\left[
3d(d-2)
-v^2(d-\ell)(d-2\ell)
\right].
\label{betapar}
\end{align}
The two longitudinal candidate values are therefore
\begin{align}
\bar k_{\parallel,\pm}^{\,2}
=
\frac{d}{2}
\left[
-\alpha_\parallel
\pm
\sqrt{\alpha_\parallel^2-4\beta_\parallel}
\right].
\label{k2parroots}
\end{align}
No universal sign statement for the longitudinal discriminant is needed for the pole skipping analysis; complex values of $k^2$ are allowed.

Several checks are immediate. At $v=0$, one has $\cC=d$ and both polarizations reduce to
\begin{align}
y^2+(\ell+d-1)y+\ell(d-2)
=
0,
\qquad
y=\frac{\bar k^2}{d}.
\end{align}
At the constant-coupling locus $d=2\ell$, the two sectors coincide and the polynomial becomes
\begin{align}
y^2+(3\ell-1)y+2\ell(\ell-1)
=
0,
\end{align}
with
\begin{align}
\bar k_1^2
=
-2\ell(\ell-1),
\qquad
\bar k_2^2
=
-4\ell^2.
\end{align}
Finally, in the particle limit $\ell=2$ and at formal $\kappa=0$, one obtains
\begin{align}
\det M_\perp^{(2)}(0)
&=
2d^2\left[(d-4)(1-v^2)+2\right],
\nonumber\\
\det M_\parallel^{(2)}(0)
&=
\frac{2(d-2)\cC^2(\cC+2d)}{3d},
\end{align}
which reproduces the corresponding dragging-string horizon determinants. For a genuine extended defect $\ell\geq3$, the constant terms \eqref{betaperp} and \eqref{betapar} are positive throughout the physical region. In the transverse-normal sector this is manifest when $2\ell-d\geq0$; when $2\ell-d<0$, the minimum occurs at $v^2=1$ and the bracket in \eqref{betaperp} reduces to $\ell(d+2\ell-4)>0$. In the longitudinal sector positivity is manifest when $d-2\ell\leq0$; when $d>2\ell$, one has $(d-\ell)(d-2\ell)<d^2$ and the bracket in \eqref{betapar} is larger than $2d(d-3)>0$. The second-resonance candidate points therefore occur at nonzero complex momentum.

\bibliographystyle{JHEP}
\bibliography{stringsbib_upd}


\end{document}